\documentclass{article}

\usepackage{PRIMEarxiv}
\usepackage{amsmath}
\usepackage{subfig}
\usepackage[utf8]{inputenc} 
\usepackage[T1]{fontenc}    
\usepackage{hyperref}       
\usepackage{url}             
\usepackage{booktabs}       
\usepackage{amsfonts}        
\usepackage{nicefrac}  
\usepackage{hyphenat}
\usepackage{microtype}      
\usepackage{lipsum}
\usepackage{upgreek}
\usepackage{fancyhdr}       
\usepackage{graphicx}       
\usepackage{multirow}
\usepackage{braket}
\usepackage{xcolor}
\usepackage{tabularx}
\graphicspath{{media/}}     

\title{Finite-Key Modeling of Satellite-to-Ground Decoy-State BB84 Protocol with a Nonideal Passive Receiver
}

\author{Anantha Kedar Sarma Inampudi\textsuperscript{1},
Saikrishna Reddy Konatham\textsuperscript{1}, Prometheus DasMahapatra\textsuperscript{1,}\thanks{Corresponding author: \href{mailto:prometheus@ampicq.in}{prometheus@ampicq.in}} \\
  \\
  \textsuperscript{1} amPICQ India Private Limited, Hyderabad, Telangana, India 
}

\begin{document}
\maketitle

\begin{abstract}
We model the finite-key performance of three-intensity, polarization-encoded decoy-state BB84 over a satellite-to-ground optical downlink with a passive receiver. The simulation combines time-dependent link loss, timing-gate acceptance, and detector noise to generate click statistics for four threshold detectors. It models basis-routing imbalance, finite polarizing beamsplitter (PBS) extinction, and unequal photon-detection efficiencies. We process each pass as single finite-key block, combining decoy-state estimation with a receiver-dependent bound on the $Z-$basis phase-error rate. We compare receiver configurations and evaluate how receiver aperture and timing-gate width affect the quantum bit error rates and the pass-average secret-key rate. We also compare placing the same attenuation in the transmission channel and inside the characterized transmitter. The two placements give the same simulated click statistics but different finite-key bounds.
\end{abstract}


\section{Introduction}
\label{sec:1}
Satellite-to-ground quantum key distribution (QKD) extends the reach of optical key distribution by using a free-space link for the satellite-to-ground path. The Micius experiment demonstrated satellite-to-ground decoy-state QKD, and subsequent work demonstrated real-time key distillation with a compact quantum microsatellite and portable optical ground stations \cite{N1,N2}. In a low-Earth-orbit downlink, the transmission varies over the pass, and the limited contact time constrains the number of detections available for parameter estimation and secret-key extraction \cite{N3,N4}.

The BB84 protocol encodes bits in two conjugate bases \cite{N5}. Practical decoy-state implementations use phase-randomized weak coherent pulses at several mean photon numbers. Intensity-resolved detection statistics allow the parties to bound the contribution of single-photon emissions even when the source also emits multiphoton pulses \cite{N6,N7,N8,N9}. In the finite-key regime, statistical fluctuations in these observations must be accounted for when bounding the single-photon counts and the phase-error rate \cite{N10}. Prior satellite studies have quantified how link loss, background light, pass geometry, and hardware constraints affect the resulting key length \cite{N3,N4,N11}. Temporal filtering adds a receiver trade-off. A narrower acceptance window rejects more background detections but also rejects signal arrivals in the tails of the timing distribution \cite{N12}.

In a passive polarization receiver, a beamsplitter routes incoming light to the two measurement arms, and threshold detectors register the polarization outcomes. Finite polarizing beamsplitter (PBS) extinction changes the probability of routing light to the wrong detector within an arm. Unequal detector efficiencies make the probability of accepting a round depend on its polarization. The relation between the observed $X$-basis error statistics and the $Z-$basis phase-error bound therefore depends on the receiver measurement model \cite{N13,N14,N15}. Detection-efficiency mismatch has been analyzed in experimental satellite QKD data by Khmelev et al.\cite{N16}, and Ivchenko et al.\cite{N17,N18} developed analytical treatments of passive basis choice with detector mismatch and applied them to a model of a satellite downlink.

In this work, we simulate three-intensity, polarization-encoded decoy-state BB84 over a prescribed satellite pass. The model converts time-dependent link transmission, timing acceptance, and detector noise into four-detector click patterns, with separate parameters for the basis split, the two PBS extinction ratios, and the four photon-detection efficiencies. We aggregate the observations over the pass and apply finite-size decoy estimation together with the passive-receiver phase-error framework of Wang et al.\cite{N19}. Cross-arm clicks constrain the multiphoton contribution at the receiver, and the resulting phase-error bound is used to calculate the single-pass secret-key length.

We compare receiver configurations to identify how detector matching and reduced $X-$arm PBS extinction affect the finite-key bound. For the reference pass, matching the detector efficiencies within each arm raises the mean pass-average secret-key rate from 53.20 to 90.41 bits/s while leaving the mean signal quantum bit error rates nearly unchanged. We also sweep the ground receiver aperture and timing-gate width to examine how signal collection, noise acceptance, and finite statistics affect the key rate.

\section{Satellite QKD System Model}
\label{sec:2}
We model a satellite-to-ground optical downlink implementing a three-intensity, polarization-encoded decoy-state BB84. The communicating parties are denoted by the usual convention—Alice (the transmitter on board a low-Earth-orbit (LEO) satellite), Bob (the receiver located at the ground station), and Eve (the potential eavesdropper). Alice transmits phase-randomized weak coherent pulses, and Bob measures them on the ground station with a passive polarization receiver. Sifted detections from the signal intensity in the $(Z)$ basis form the raw key. The detection and error counts resolved by intensity and basis provide the inputs to the finite-key analysis described in Section \ref{sec:3}. The numerical settings for the reference pass and sensitivity studies are given in the subsequent sections.

 The optical transmission $\eta_\mathrm{opt}$ describes the common link loss up to the receiver, and the timing acceptance $\eta_\mathrm{time}$ accounts for the fraction of signal arrivals inside the gate. The arm weights $r_Z$ and $r_X$ describe the passive optical split. Within each arm, the PBS extinction ratio sets the polarization leakage between ports, and the individual detector efficiencies $\eta_j$ determine how light routed to these ports contributes to the click statistics.

\subsection{Satellite pass and optical link}
We divide a pass duration $T_{\mathrm{pass}}$ into time bins of nominal width $\Delta t$, with $t=0$ at peak elevation. The link is evaluated at each bin midpoint $t_i$. The modeling used for the elevation profile and flat-earth slant range are:
\begin{equation}
    E_i=E_{\max}\cos\left(\frac{\pi t_i}{T_{\mathrm{pass}}}\right),
\qquad
R_i=\frac{h}{\sin E_i},
\qquad |t_i|<\frac{T_{\mathrm{pass}}}{2},
\end{equation}
here $h$ is the satellite altitude. This geometry provides a symmetric, illustrative pass for comparing receiver configurations. The pulse budget in each bin is obtained by differencing the rounded cumulative budgets at its two edges. This gives a total of $(\operatorname{round}(f_{\mathrm{rep}}T_{\mathrm{pass}}))$ emitted pulses, where $f_{\mathrm{rep}}$ is the source repetition rate.

The optical transmission in bin $(i)$, before temporal filtering and detector response is
\begin{equation}
 \eta_\mathrm{opt,i} =   T_{\mathrm{sys}}
\min\!\left\{1,\left(\frac{D_r}{R_i\theta_{\mathrm{full}}}\right)^2\right\}
\exp\!\left(-\frac{\alpha}{\sin E_i}\right)
\exp\!\left[-2\left(\frac{\sigma_p}{\theta_{\mathrm{full}}/2}\right)^2\right]
\end{equation}
here, $D_r$ is the receiver aperture diameter and $\theta_\mathrm{full}$ is the full angle beam divergence. The collection term uses the ratio of aperture area to beam area, the atmospheric term uses the vertical optical depth $\alpha$, and the fixed pointing term is parameterized by the angular scale $\sigma_p$. The factor $T_\mathrm{sys}$ collects common optical throughput.

\subsection{Timing gate and detector noise}
Bob accepts detections within a window of width $T_g$ centered on the expected arrival time. We model pulse broadening and timing jitter as independent Gaussian contributions with standard deviations $\sigma_\mathrm{pulse}$ and $\sigma_\mathrm{jit}$, respectively. The probability of accepting a signal arrival and the resulting gated link transmission are:
\begin{equation}
    \sigma_{\mathrm{eff}}^2=\sigma_{\mathrm{pulse}}^2+\sigma_{\mathrm{jit}}^2,
\qquad
\eta_{\mathrm{time}}=
\operatorname{erf}\left(\frac{T_g}{2\sqrt{2} \sigma_{\mathrm{eff}}}\right),
\qquad
\eta_{\mathrm{link},i}=\eta_{\mathrm{opt},i}\eta_{\mathrm{time}}
\end{equation}
Signals or any pulses arriving outside the window contribute to loss. Dark and background counts are modeled as independent Poisson processes for each detector. For detector $j$, the probability of at least one noise click in the gate is:
\begin{equation}
    d_j=1-\exp\left[-\left(R_{\mathrm{dark},j}+R_{\mathrm{bg},j}\right)T_g\right]
\end{equation}
where the two rates are specified per detector. A wider gate therefore increases signal acceptance as well as the noise probability per pulse.

\begin{figure}[t]
    \centering
    \includegraphics[width=1.0\linewidth]{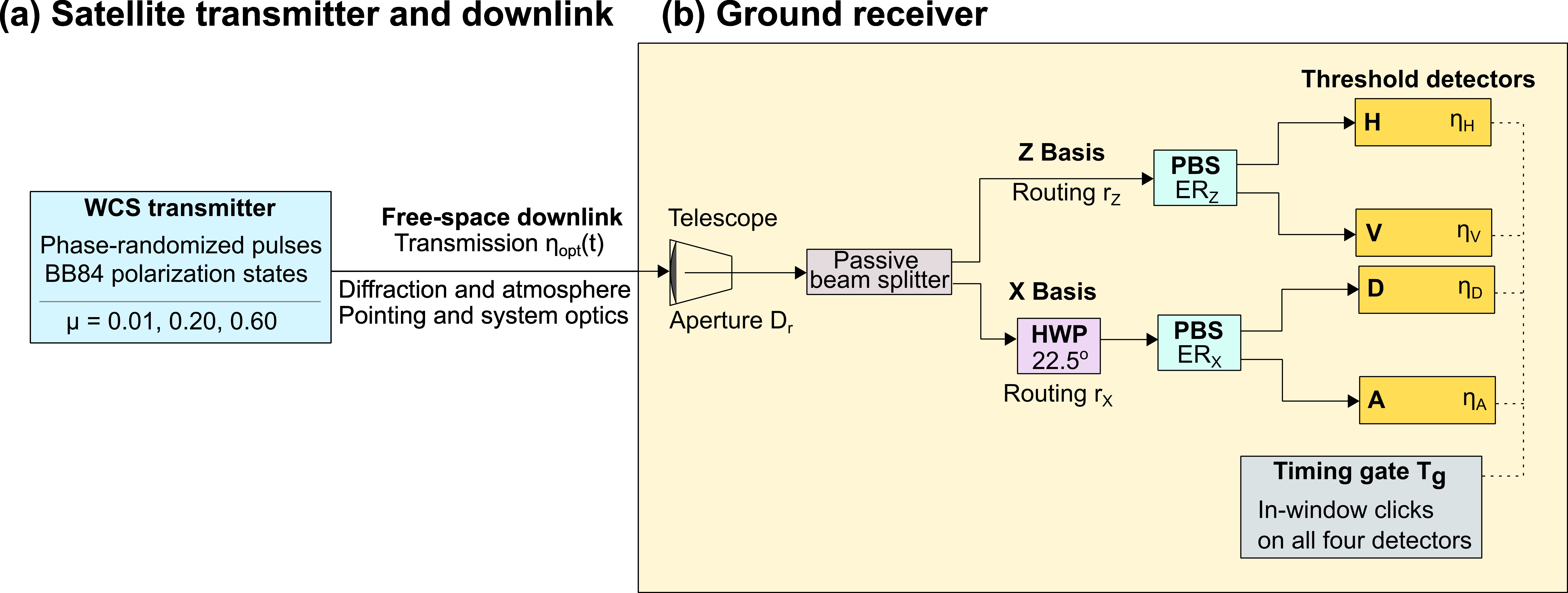}
    \caption{Satellite-to-ground decoy-state BB84 link and passive polarization receiver. (a) The satellite transmits phase-randomized weak coherent pulses at three intensities over a free-space downlink. (b) A passive beamsplitter routes light collected by the ground telescope into the $Z$ and $X$ arms. The $Z$ arm resolves $H/V$ polarization, while a half-wave plate at $22.5^\circ$ followed by a PBS resolves $D/A$ polarization in the $X$ arm. Solid arrows indicate optical paths and dashed lines connect the detector outputs to the common timing window $T_g$.}
    \label{fig:Schematic}
\end{figure}

\subsection{Source, passive receiver, and sifting}

For each pulse, Alice independently chooses an intensity $\mu_k$, $k \in \{a,b,c\}$, with probability $p_k$, a preparation basis $A \in \{Z,X\}$, and a uniformly random bit $(x)$. The polarization states are (i) horizontal and vertical $(H,V)$ in the $Z$ basis (ii) diagonal and anti-diagonal $(D,A)$ in the $X$ basis. The photon number at intensity $\mu_k$ follows a Poisson distribution with mean $\mu_k$. Figure \ref{fig:Schematic} shows a schematic of the proposed QKD system. Alice transmits phase-randomized weak coherent pulses by selecting one of the three intensity classes- (i) signal $\mu=0.60$, (ii) decoy $\mu=0.20$, (iii) weakest decoy $\mu=0.01$ and encoding the bit into polarization. In the simulation, a multinomial draw allocates the pulse budget of each bin among the intensity, basis, and bit combinations.

Bob's passive beam splitter directs the incoming light into two polarization-analysis arms. The $Z$ and $X$ arm fractions are obtained by normalizing the weights $(p_Z^B(1+\delta_{\mathrm{basis}}))$ and $((1-p_Z^B)(1-\delta_{\mathrm{basis}}))$ to the specified receiver throughput. Here, $p_Z^B$ is the nominal optical split toward $Z$, and $\delta_{\mathrm{basis}}$ adjusts the relative routing/asymmetry in the bases. This asymmetry primarily arises due to the differences in the transmission across the $Z$ and $X$ paths. This $\delta_\mathrm{basis}$ can be calculated by performing a calibration experiment as follows:
\subsubsection*{Calibration experiment to find $\delta_\mathrm{basis}$}
Assuming that $t_Z$ and $t_X$ are transmissions along the $Z$ and $X$ paths respectively. For the calibration, let $N_\mathrm{cal}$ pulses from a known WCS of $\mu_\mathrm{cal}$ are sent through the channel. Along the $Z-$path, the signal click probability is $p_Z^\mathrm{sig}=1-e^{-\mu_\mathrm{cal}t_Z}$. Similarly, the noise/dark/background clicks probability is $p_n=1-e^{-(R_\mathrm{dark}+R_\mathrm{bg})T_g}$. If the signal and noise are independent, then the probability of no observed click is:
\begin{equation}
    P(\mathrm{no ~click}) = P(\mathrm{no ~signal ~click})\times P(\mathrm{no ~noise ~click})
\end{equation}
From this, we get the probability of observing a click as:
\begin{equation}
    p_Z^\mathrm{obs} = 1-(1-p_n)e^{-\mu_\mathrm{cal}t_Z}
    \label{eq:6}
\end{equation}
Similarly, we get $p_X^\mathrm{obs}$ as:
\begin{equation}
    p_X^\mathrm{obs} = 1-(1-p_n)e^{-\mu_\mathrm{cal}t_X}
    \label{eq:7}
\end{equation}
From Equations \ref{eq:6} and \ref{eq:7}, we can extract the $\delta_\mathrm{basis}$ as:
\begin{equation}
    \delta_\mathrm{basis} = \frac{t_Z-t_X}{t_Z+t_X} = \frac{\ln(\frac{1-p_Z^\mathrm{obs}}{1-p_X^\mathrm{obs}})}{\ln{(\frac{(1-p_Z^\mathrm{obs})(1-p_X^\mathrm{obs})}{(1-p_n)^2})}}
    \label{eq:8}
\end{equation}
So if calibration gives counts as $C_Z^\mathrm{cal}$, $C_X^\mathrm{cal}$ and the number of pulses sent were $N_Z^\mathrm{cal}$, $N_X^\mathrm{cal}$, we can estimate the probabilities from $p_Z^\mathrm{obs} = \frac{C_Z^\mathrm{cal}}{N_Z^\mathrm{cal}}$ and $p_X^\mathrm{obs} = \frac{C_X^\mathrm{cal}}{N_X^\mathrm{cal}}$. We substitute these probabilities in Equation \ref{eq:8} to find the final value of $\delta_\mathrm{basis}$.

We model the polarization misalignment as a fixed rotation through angle $\phi$, with $\sin^2\phi=e_d$. In arm $(B)$, the PBS extinction ratio $ER_B$ in decibels gives a leakage fraction $(\ell_B=(1+10^{ER_B/10})^{-1})$. An ideal within-arm port fraction $(u)$ is then mapped to $(\ell_B+(1-2\ell_B)u)$. This yields the optical routing fraction $(r_{A,x,j})$ into each of the four detector channels.

For a pulse prepared in state $(A,x)$ at intensity $\mu_k$ in bin $i$, the mean number of signal registrations in detector $j$ is:
\begin{equation}
    \lambda_j=\mu_k\eta_{\mathrm{link},i}r_{A,x,j}\eta_j
\end{equation}
here, $\eta_j$ is its photon detection efficiency. The threshold click probability is:
\begin{equation}
    p_{\mathrm{click},j}=1-(1-d_j)e^{-\lambda_j}
\end{equation}
Under the modeled linear optics and independent detector noise, the click probabilities determine a distribution over the 16 four-detector click patterns. We sample this distribution separately for each bin and preparation class. A single click assigns Bob the corresponding basis and bit. A double click confined to one arm assigns one uniformly random bit in that basis. Events with clicks in both arms are recorded separately for parameter estimation and excluded from the sifted strings.

A detection is sifted when Bob's assigned basis matches Alice's preparation basis. A bit error occurs when their assigned bits disagree. Let $N_{i,k,B}$ and $M_{i,k,B}$ denote the sifted detection and error counts, respectively. The pass-integrated quantum bit error rate is
\begin{equation}
    Q_{k,B}=\frac{\sum_i M_{i,k,B}}{\sum_i N_{i,k,B}}
\end{equation}
We report $Q_{c,Z}$ and $Q_{c,X}$ as the signal QBERs. The finite-key calculation uses the integrated detection and error counts for each intensity and basis, together with the signal cross-click count.

\section{Finite-Key Security Analysis}
\label{sec:3}
We treat each satellite pass as one finite-key block. Let $N_{k,B}$ and $M_{k,B}$ denote the pass-integrated sifted detection and bit-error counts for intensity $k\in\{a,b,c\}$ and matched basis $B\in\{Z,X\}$. The signal-intensity $(Z)$ detections form the raw key. We first bound the number of these detections that originate from single-photon emissions by Alice. We then use the receiver model, cross-arm clicks, and $(X)$-basis observations to bound the phase error and calculate the final secret-key length.

\subsection{Decoy-state estimation of single-photon counts}
For phase-randomized pulses, the probability of emitting $(n)$ photons at intensity $\mu_k$ is:
\begin{equation}
    P_n(\mu_k)=e^{-\mu_k}\mu_k^n/n!
\end{equation}
The decoy analysis assumes fixed intensities, independent source choices, and indistinguishable emitted states across intensity settings at fixed photon number, preparation basis, and bit. Intensity labels are disclosed after quantum detection. Conditional on the photon-number and detection record, the probability that an $n$-photon event carries intensity label $k$ is $p_kP_n(\mu_k)/\tau_n$, where $\tau_n=\sum_j p_jP_n(\mu_j)$. Writing $K_{n,B}$ for the hidden sifted $n$-photon count in basis $B$ divided by $\tau_n$, the conditional mean is:
\begin{equation}
    \overline N_{k,B}=p_k\sum_{n=0}^{\infty}P_n(\mu_k)K_{n,B}
\end{equation}
We obtain one-sided bounds on these means from the observed counts by inverting the Chernoff exponent $D(x|m)=x\ln(x/m)+m-x$, where $x$ is the observation and $m$ is the candidate mean. The mean endpoint on the required side of $x$ satisfies $D(x|m)=\ln(1/\epsilon)$ for the allocated tail probability $\epsilon$.

We use a three-intensity determinant estimator in the fixed-intensity limit, following the construction used by Li et al.\cite{N2}. Its weights $w_k$ satisfy:
\begin{equation}
    \sum_k w_kp_kP_n(\mu_k)=
\begin{cases}
0, & n=0,2,\\
p_cP_1(\mu_c), & n=1.
\end{cases}
\end{equation}
For $(\mu_a<\mu_b<\mu_c)$, the weights have signs $(-,+,-)$, and the net coefficient of each term with $n\geq 3$ is nonpositive. A lower bound on the conditional mean of signal single-photon detections is therefore:
\begin{equation}
    \max\!\left\{
0,\,
w_a\overline{N}_{a,B}^{\,U}
+w_b\overline{N}_{b,B}^{\,L}
+w_c\overline{N}_{c,B}^{\,U}
\right\}
\end{equation}
A second, forward Chernoff step converts this mean lower bound to an integer lower bound $s_{1c,B}^{L}$ on the realized count. We apply the calculation separately in each basis to the integrated pass observations.

\subsection{Passive-receiver phase-error bound}
We apply the passive-receiver framework of Wang, Tupkary, and Nahar \cite{N19} to the receiver and click rules of Section \ref{sec:2}. The analysis assumes a fixed, memoryless linear optical receiver with characterized routing, PBS leakage, detector efficiencies, and independent per-gate noise. Here, $n_A$ denotes the photon number emitted by Alice, and $m_B$ denotes the photon number at the input of Bob's modeled receiver, after the common link loss and timing acceptance. We assign a privacy contribution to the subset of signal $Z$ rounds with $n_A=m_B=1$.
\subsubsection*{Bounding the single-photon subset}
Let $E_j$ be the one-photon signal registration operator for detector $j$, before gate noise. These operators incorporate the arm routing, polarization rotation, PBS leakage, and detector efficiency. Write $E_Z=E_H+E_V$ and $E_X=E_D+E_A$. For $m_B\geq 2$, registrations from two photons in opposite arms suffice to produce a cross click. The two-photon event operator $E_Z \otimes E_X + E_X \otimes E_Z$ satisfies:
\begin{equation}
    E_Z\otimes E_X+E_X\otimes E_Z
\succeq \lambda_\times (I_2\otimes I_2),
\qquad
\lambda_\times =
2\lambda_{\min}(E_Z)\lambda_{\min}(E_X)
\end{equation}
where, $I_2$ is the identity on the single-photon polarization space and $(\succeq)$ denotes the positive-semidefinite ordering. The inequality remains valid upon restriction to the symmetric two-photon subspace. Thus, $\lambda_\times$ is a lower bound on the cross-click probability for a multiphoton input under the stated receiver model.

Additional photons or noise can add clicks under the threshold-detector model. We use the observed signal cross-click count and this probability floor to upper-bound the number of signal rounds with $m_B\geq 2$. Specifically, with $(\overline C_c^U)$ the inverse-Chernoff upper endpoint for the signal cross-click count, we use $(U_{\geq2}^{B}=\lceil\overline C_c^U/\lambda_\times\rceil)$, capped by the number of emitted signal slots. We also bound the number of accepted $Z$ rounds with $m_B=0$ by $(U_{0,Z}^{B})$, using the probability of a noise-only $Z$-arm outcome, Alice's $Z$ preparation probability, and an upper Bernstein tail over the signal slots. The retained subset then has lower count
\begin{equation}
    L_Z=\max\!\left\{0,\ s_{1c,Z}^{L}-U_{\geq2}^{B}-U_{0,Z}^{B}\right\}
\end{equation}

\subsubsection*{Relating $X$ tests to $Z$ phase errors}
On the $m_B=1$ subspace, we combine the registration operators with the independent noise pattern probabilities to construct Bob's conclusive bit-outcome operators. The same-arm double-click operator is shared equally between its two bit outcomes. The resulting $Z$ and $X$ conclusive operators, weighted by Alice's corresponding basis probabilities, are denoted by $T_Z$ and $T_X$. We normalize them on the total conclusive support and construct the observed $X$-error operator $\Gamma_X$ and the virtual $Z$-phase-error operator $\Gamma_\mathrm{ph}$ using the corresponding test and key filters. The comparison uses the receiver dependent constants
\begin{equation}
    a_{\mathrm{sc}}=\frac{\operatorname{tr}T_X}{\operatorname{tr}T_Z},
\qquad
\delta_{\mathrm{POVM}}
=\left|\Gamma_X-a_{\mathrm{sc}}\Gamma_{\mathrm{ph}}\right|_\infty
\end{equation}
where, $(|\cdot|\infty)$ is the operator norm. This mismatch term accounts for differences in how the two filters select events. It is distinct from the optical routing parameter $(\delta{\mathrm{basis}})$.

Let $U_X$ and $M_X^U$ be upper bounds on the signal $X$ detection and error counts originating from Alice's single-photon emissions, respectively. For each quantity, we form the difference of the Poisson-normalized conditional means at $\mu_b$ and $\mu_a$, taking the upper endpoint of $(b)$ and lower endpoint of $(a)$. The difference cancels the vacuum contribution, and the higher photon-number terms contribute nonnegatively. We convert the resulting upper mean to an integer count bound using a Bernstein tail and cap it by the corresponding observed signal total. These bounds also cover the subset with $(m_B=1)$.

With $(S=L_Z+U_X)$, the phase-error upper bound on the retained $(Z)$ subset is
\begin{equation}
   \phi_Z^U= \min\!\left\{
1,
\frac{M_X^{U}}{a_{\mathrm{sc}}L_Z}
+\frac{\delta_{\mathrm{POVM}}S}{a_{\mathrm{sc}}L_Z}
+\left(1+\frac{1}{a_{\mathrm{sc}}}\right)
\frac{\sqrt{2S\ln(1/\epsilon_{\mathrm{tail}})}}{L_Z}
\right\}
\end{equation}
here, $\epsilon_{\mathrm{tail}}$ is the probability allocated to each of the two Azuma terms. The expression on the right decreases with the good $Z$ count and increases with the good $X$ count, which permits the substitution of $L_Z$ and $U_X$. If either count bound is zero, we set $\phi_Z^{U}=1$.

\subsubsection*{Secret-key length and rate}
The privacy term is $L_Z[1-h_2(\min{\phi_Z^{U},1/2})]$, where $h_2(q)=-q\log_2q-(1-q)\log_2(1-q)$ is the binary entropy. For an accepted block, we calculate
\begin{equation}
    \ell=
\max\!\left\{
0,
\left\lfloor
L_Z[1-h_2(\min{\phi_Z^{U},1/2})]
-\lambda_{\mathrm{EC}}-v_{\mathrm{EV}}-v_{\mathrm{PA}}
\right\rfloor
\right\}
\end{equation}
where, $\lambda_{\mathrm{EC}}$ is the assumed reconciliation leakage cap and $v_{\mathrm{EV}}=\left\lceil\log_2(2/\epsilon_{\mathrm{EV}})\right\rceil,
v_{\mathrm{PA}}=\left\lceil2\log_2[1/(2\epsilon_{\mathrm{PA}})]\right\rceil
$
are the verification and privacy-amplification deductions. We report $(\ell)$ in bits per pass and $(\ell/T_{\mathrm{pass}})$ as the pass-average secret-key rate. The calculation assumes successful reconciliation within the stated cap and successful key verification. Section \ref{sec:4} describes how the cap is chosen for each simulated configuration.

We allocate $\epsilon_{\mathrm{count}}$ across the eight one-sided decoy count terms and $\epsilon_{\mathrm{phase}}$ across the ten terms used in the receiver and phase analysis. A union bound gives $\epsilon_{\mathrm{PE}}=\epsilon_{\mathrm{count}}+\epsilon_{\mathrm{phase}}$. The key security parameter under the stated model is $2\sqrt{\epsilon_{\mathrm{PE}}}+\epsilon_{\mathrm{PA}}+\epsilon_{\mathrm{EV}}$, excluding authentication.

\section{Simulation Setup}
\label{sec:4}
We simulate an illustrative zenith pass at a satellite altitude of 500 km. The 600s pass is divided into 1s bins. At a pulse repetition rate of 10 MHz, Alice emits $6.0\times 10^9$ pulses over the pass. We aggregate the detection and error counts across the bins and process the full pass as a single finite-key block. Table \ref{tab:reference_parameters} summarizes the reference configuration.
\begin{table}[htbp]
  \centering
  \caption{Reference parameters for the satellite downlink and passive receiver.}
  \label{tab:reference_parameters}
  \renewcommand{\arraystretch}{1.25}
  \begin{tabularx}{\textwidth}{@{} >{\raggedright\arraybackslash}p{1.8cm} >{\raggedright\arraybackslash}X >{\raggedleft\arraybackslash}p{4.6cm} @{}}
    \toprule
    \textbf{Component} & \textbf{Parameter} & \textbf{Reference value} \\
    \midrule
    Pass & Altitude ($h$), peak elevation ($E_{\mathrm{max}}$) & $500\text{ km}$, ($90^\circ$) \\
    Pass & Duration ($T_{\mathrm{pass}}$), bin width ($\Delta t$) & $600\text{ s}$, $1\text{ s}$ \\
    Optical link & Receiver aperture ($D_r$), full-angle divergence ($\theta_{\mathrm{full}}$) & $0.40\text{ m}$, ($10\,\mu\mathrm{rad}$) \\
    Optical link & Vertical optical depth ($\alpha$), pointing scale ($\sigma_p$), common throughput ($T_{\mathrm{sys}}$) & ($0.08,\, 1\,\mu\mathrm{rad},\, 0.50$) \\
    Source & Pulse repetition rate ($f_{\mathrm{rep}}$) & $10\text{ MHz}$ \\
    Source & Intensities (($\mu_a,\mu_b,\mu_c$)) and selection probabilities (($p_a,p_b,p_c$)) & ($(0.01,0.20,0.60)$), ($(0.10,0.20,0.70)$) \\
    Basis selection & Alice's ($Z$)-basis probability ($p_Z^A$), Bob's nominal ($Z$)-arm split ($p_Z^B$) & ($0.50,\, 0.50$) \\
    Receiver & Relative routing imbalance ($\delta_{\mathrm{basis}}$), receiver throughput & ($0.01630824,\, 1.00$) \\
    Receiver & Polarization rotation parameter ($e_d=\sin^2\phi$), PBS extinction (($ER_Z,ER_X$)) & ($0.015,\, (30,30)$) dB for the PBSs \\
    Detectors & Photon detection efficiencies in ($H,V,D,A$) order & ($(0.70,0.68,0.69,0.71)$) \\
    Detectors & Detected dark and background rates per detector & ($100$) and ($1000\,\mathrm{s}^{-1}$), respectively \\
    Timing & Gate width ($T_g$), optical pulse FWHM, timing-jitter FWHM & $500\text{ ps}$, $100\text{ ps}$, $200\text{ ps}$ \\
    \bottomrule
  \end{tabularx}
\end{table}
For each configuration, we set the reconciliation leakage cap before sampling the pass. We evaluate the expected signal $Z$ detection and error counts, $(\overline N_{c,Z})$ and $(\overline M_{c,Z})$, using the physical model of Section \ref{sec:2}. The leakage cap is:
\begin{equation}
\lambda_\mathrm{EC} =    \left\lceil
f_{\mathrm{EC}}\times \overline N_{c,Z}\times h_2(\overline Q_{c,Z})
\right\rceil,
\qquad
\overline Q_{c,Z}=\frac{\overline M_{c,Z}}{\overline N_{c,Z}}
\end{equation}
We set $f_{\mathrm{EC}}=1.2275$ to four decimal places by calibrating it to a cap of $120,000$ bits for the reference configuration. We apply the same factor at every setting, allowing the cap to scale with the expected sifted block size and QBER. The resulting cap is held fixed across realizations of a given setting. The finite-key estimator uses the sampled integer counts for each realization. The reported key rates assume successful reconciliation within the cap and successful verification.

We use $\epsilon_{\mathrm{count}}=\epsilon_{\mathrm{phase}}=10^{-22}$ and $\epsilon_{\mathrm{EV}}=\epsilon_{\mathrm{PA}}=10^{-11}$ for each pass. With the accounting in Section \ref{sec:3}, these choices give a key security parameter of $4.83\times10^{-11}$, excluding authentication.

\subsubsection*{Receiver comparisons and sensitivity sweeps}
We compare the reference receiver with two variants at $D_r=0.40~\mathrm{m}$ and $T_g=500~\mathrm{ps}$. In the first, the detector efficiencies are matched within each basis arm, giving $(0.69,0.69,0.70,0.70)$ in $(H,V,D,A)$ order. This preserves the mean efficiency within each arm and isolates the effect of detector mismatch. In the second, we reduce the $X$-arm PBS extinction ratio from 30 to 20 dB while keeping the $Z-$arm PBS and detector efficiencies at their reference values.

We then vary the receiver aperture and timing gate separately. The aperture diameter is swept from 0.15 to 0.75 m in 0.025 m steps, with the gate width and per-detector noise rates fixed at their reference values. At the reference aperture of 0.40 m, the gate width is sampled at 100-300 ps in 50 ps steps, at 350-800 ps in 25 ps steps, and at 900, 1000, 1250, 1500, 2000, and 2500 ps. The gate sweep changes both the signal acceptance and the noise probability per gate according to Section \ref{sec:2}.

We use seed 12345 to illustrate the reference calculation. For the receiver comparisons and both sensitivity sweeps, we use 20 Monte Carlo realizations per setting with the same seed set, 12345-12364. We report the mean signal QBER in each basis and the mean pass-average secret-key rate. The rate bands show one sample standard deviation across realizations and describe the count fluctuations for the prescribed pass.

\section{Results}
\begin{figure}[t]
    \centering
    \includegraphics[width=0.8\linewidth]{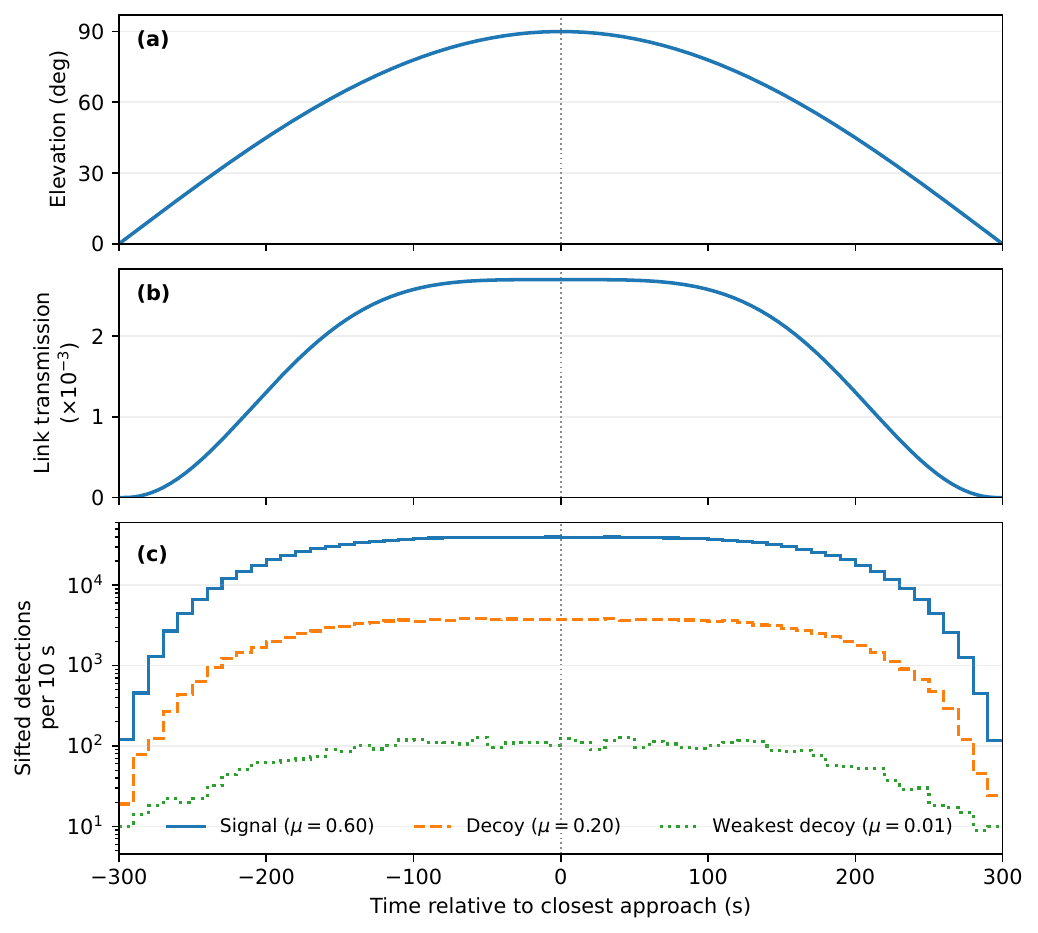}
    \caption{Time-resolved results for the 600\,s reference pass (seed 12345). (a) Satellite elevation angle, (b) common link transmission including timing-gate acceptance, and (c) sifted detections for the signal $\mu_c=0.60$, decoy $\mu_b=0.20$, and weakest decoy $\mu_a=0.01$ intensities. The detections in panel (c) are summed over the matched $Z$ and $X$ bases and shown in 10\,s bins on a logarithmic scale. The dotted line marks closest approach at $t=0$.}
\label{fig:qkd_time_resolved_reference_pass}
\end{figure}

Figure \ref{fig:qkd_time_resolved_reference_pass} shows how the reference link and sifted counts evolve over the pass. Near the closest approach, the shorter slant range and lower atmospheric attenuation give a peak gated transmission of $2.704\times 10^{-3}$ before receiver routing and detector efficiencies are applied. The sifted counts follow the broad transmission profile, with larger relative fluctuations for the weakest decoy because it yields fewer detections per bin. Over the full pass, Bob records 772,067 sifted signal detections in $Z$ and 757,976 in $X$, with corresponding QBERs of $1.7234\%$ and $1.7462\%$. The detection and error counts are aggregated by intensity and basis for the finite-key calculation.

The decoy analysis gives a lower bound of 337,098 sifted signal $Z$ rounds originating from single photon emissions from Alice. After accounting for vacuum and multiphoton inputs at Bob, the lower bound on the subset with $(n_A=m_B=1)$ is $(L_Z=329{,}759)$. The phase-error upper bound on this subset is $12.3223\%$, giving a privacy term of 152,165.45 bits. Subtracting the 120,000-bit reconciliation cap and the 110 bits allocated to verification and privacy amplification gives a finite-key length of 32,055 bits per pass. This corresponds to 53.42 bits/s over the 600 s pass, or $5.34\times 10^{-6}$ secret bits per emitted pulse, conditional on successful reconciliation and verification. The comparisons below summarize the results across 20 realizations per setting.

\subsection*{Effect of receiver imperfections}
Table \ref{tab:receiver_comparison} compares the reference receiver with the two variants described in Section \ref{sec:4}. Matching the detector efficiencies within each arm leaves the mean signal QBER nearly unchanged in both bases. The mean phase-error upper bound nevertheless decreases from $12.319\%$ to $10.014\%$, and the mean key rate increases from 53.20 to 90.41 bits/s. In the matched configuration, the normalized conclusive filters are proportional in the modeled single-photon subspace, and the operator mismatch correction is negligible. This comparison shows that similar signal QBERs can yield substantially different finite-key bounds when the receiver selects the key and test events differently.

\begin{table}[htbp]
  \centering
  \caption{Receiver comparison over 20 realizations per configuration. Key rates are pass averages, reported as mean $\pm$ sample standard deviation.}
  \label{tab:receiver_comparison}
  \renewcommand{\arraystretch}{1.3}
  \begin{tabularx}{\textwidth}{@{} >{\raggedright\arraybackslash}X >{\raggedleft\arraybackslash}p{1.9cm} >{\raggedleft\arraybackslash}p{1.9cm} >{\raggedleft\arraybackslash}p{2.3cm} >{\raggedleft\arraybackslash}p{2.7cm} @{}}
    \toprule
    \textbf{Receiver configuration} & \textbf{Mean ($Z$) QBER (\%)} & \textbf{Mean ($X$) QBER (\%)} & \textbf{Mean ($\phi_Z^U$) (\%)} & \textbf{Secret-key rate (bits/s)} \\
    \midrule
    Reference, ($ER_Z=ER_X=30$) dB & $1.741$ & $1.749$ & $12.319$ & ($53.20\pm3.55$) \\
    Matched detector efficiencies within each arm & $1.744$ & $1.747$ & $10.014$ & ($90.41\pm4.32$) \\
    ($ER_Z=30$) dB, ($ER_X=20$) dB & $1.741$ & $2.613$ & $14.214$ & ($24.70\pm3.76$) \\
    \bottomrule
  \end{tabularx}
\end{table}

Reducing the $X$-arm PBS extinction ratio from 30 to 20 dB raises the mean $X$-basis QBER from $1.749\%$ to $2.613\%$, while the $Z$-basis QBER remains at approximately $1.741\%$. The additional $X$ errors weaken the inferred bound on the $Z$ phase-error rate. Its mean upper bound rises to $14.214\%$, and the mean key rate falls to 24.70 bits/s. Thus, the quality of the $X$-arm PBS affects the key obtained from $Z$ detections through parameter estimation.

\begin{figure}[t]
    \centering
    \includegraphics[width=0.8\linewidth]{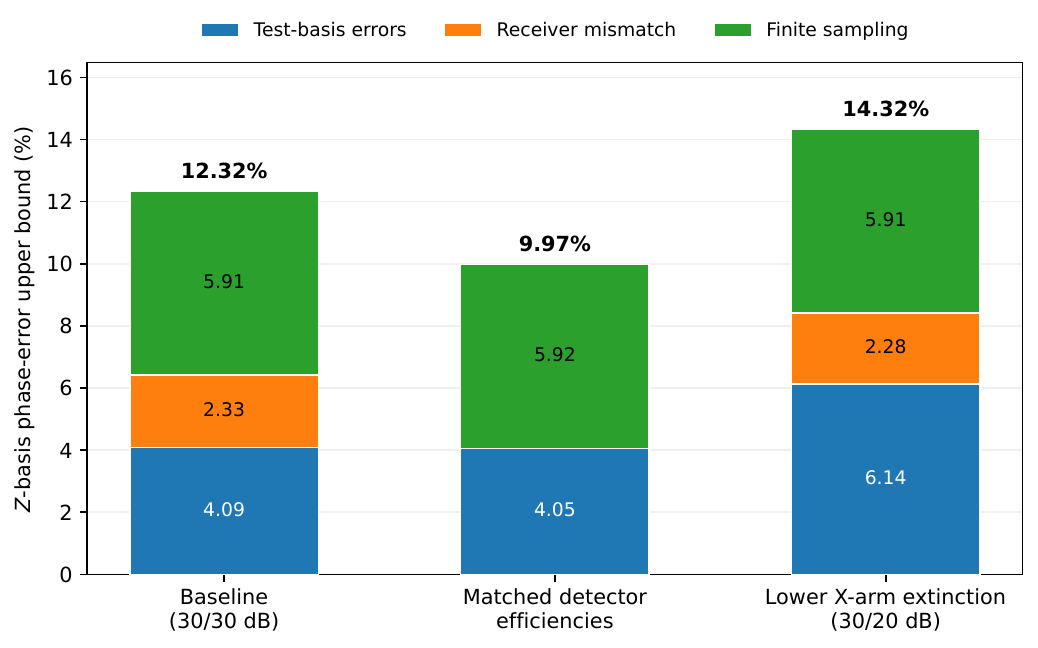}
    \caption{Contributions to the $Z$-basis phase-error upper bound $\phi_Z^U$ for the reference receiver, the receiver with matched detector efficiencies within each arm, and the receiver with reduced $X$-arm PBS extinction. All three configurations use seed 12345. The segments show the test-basis error, receiver-mismatch, and finite-sampling contributions in percentage points. The total bound is labeled above each bar.}
    \label{fig:qkd_phase_error_bound}
\end{figure}

Figure \ref{fig:qkd_phase_error_bound} shows which terms in the phase-error bound change in the representative realization. Matching the detector efficiencies within each arm reduces the receiver-mismatch contribution from 2.33 percentage points to a negligible value, while the test-basis error term changes only slightly. When the $X$-arm PBS extinction ratio is reduced, the test-basis error contribution rises from 4.09 to 6.14 percentage points. The finite-sampling contribution stays between 5.91 and 5.92 percentage points across the three cases. The two receiver changes therefore affect different terms in the bound.

\subsection*{Sensitivity to aperture diameter and timing-gate width}
\begin{figure}[t]
    \centering
    \includegraphics[width=0.8\linewidth]{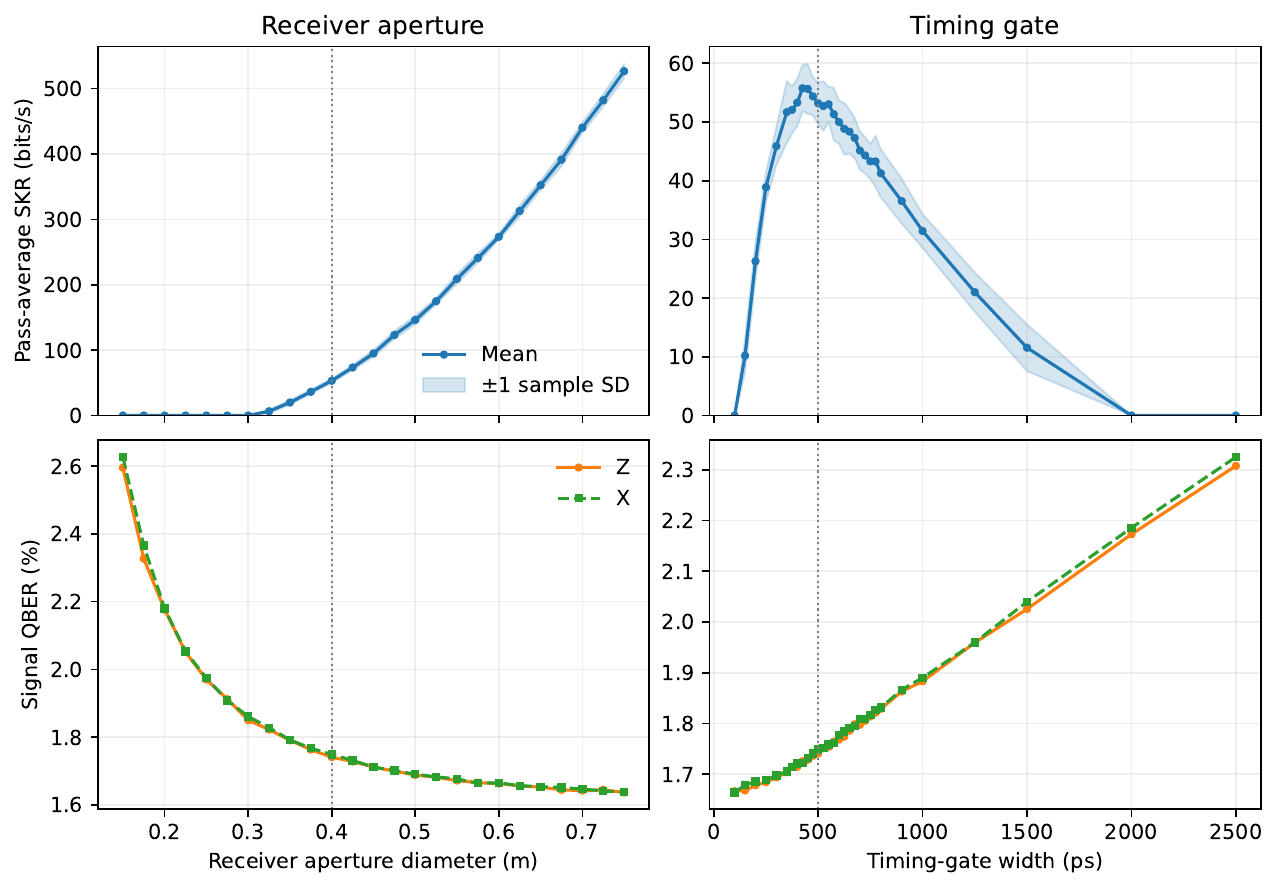}
    \caption{Sensitivity to receiver aperture diameter (left) and timing-gate width (right). The upper panels show the mean pass-average secret-key rate and one sample standard deviation across 20 realizations. The lower panels show the mean signal QBER in $Z$ and $X$. Dotted vertical lines mark the reference settings of 0.40 m and 500 ps.}
    \label{fig:qkd_aperture_gate}
\end{figure}

Figure \ref{fig:qkd_aperture_gate} shows the aperture and timing-gate sweeps. With the detected noise rates held fixed, increasing the aperture improves signal collection and reduces the fraction of sifted detections due to noise. At $D_r=0.300~\mathrm{m}$, the finite-key bound is zero in all 20 realizations. At the next sampled diameter, $0.325~\mathrm{m}$, all 20 realizations give positive bounds, with a mean rate of $6.48\pm 2.75$ bits/s. The mean rate rises to $53.20\pm 3.55$ bits/s at $0.40~\mathrm{m}$ and $146.14\pm 6.41$ bits/s at $0.50~\mathrm{m}$ as the sifted block grows. The transition between the two sampled diameters depends on the link and noise settings of this study.

The gate sweep shows a trade-off between signal acceptance and noise. At 100 ps, both signal QBERs are approximately $1.67\%$, yet the reduced sifted block gives a zero finite-key bound in all 20 realizations. Increasing the gate width to 425 ps raised the mean sifted $Z-$basis signal count from $3.12\times 10^5$ to $7.58\times 10^5$ per pass and reduced the mean upper bound on the $Z-$basis phase-error rate from $16.72\%$ to $12.27\%$. The highest sampled mean rate is $55.76\pm 3.96$ bits/s at 425 ps, where the gate accepts approximately $97.5\%$ of signal arrivals. The neighboring 450 ps setting gives $55.64\pm 4.23$ bits/s, indicating a broad peak at sampled resolution. Relative to the 500 ps reference, the 425 ps setting increases the mean rate by 2.56 bits/s, or $4.8\%$, with a sample standard deviation of 4.74 bits/s for the differences paired by seed. At wider gates, signal acceptance approaches saturation while the noise probability per gate continues to rise. The mean key rate falls to $31.44\pm 2.88$ bits/s at 1000 ps, and all 20 bounds are zero at 2000 ps.

\subsection*{Validation check: Loss-induced invariance}
\begin{figure}[t]
    \centering
    \includegraphics[width=0.8\linewidth]{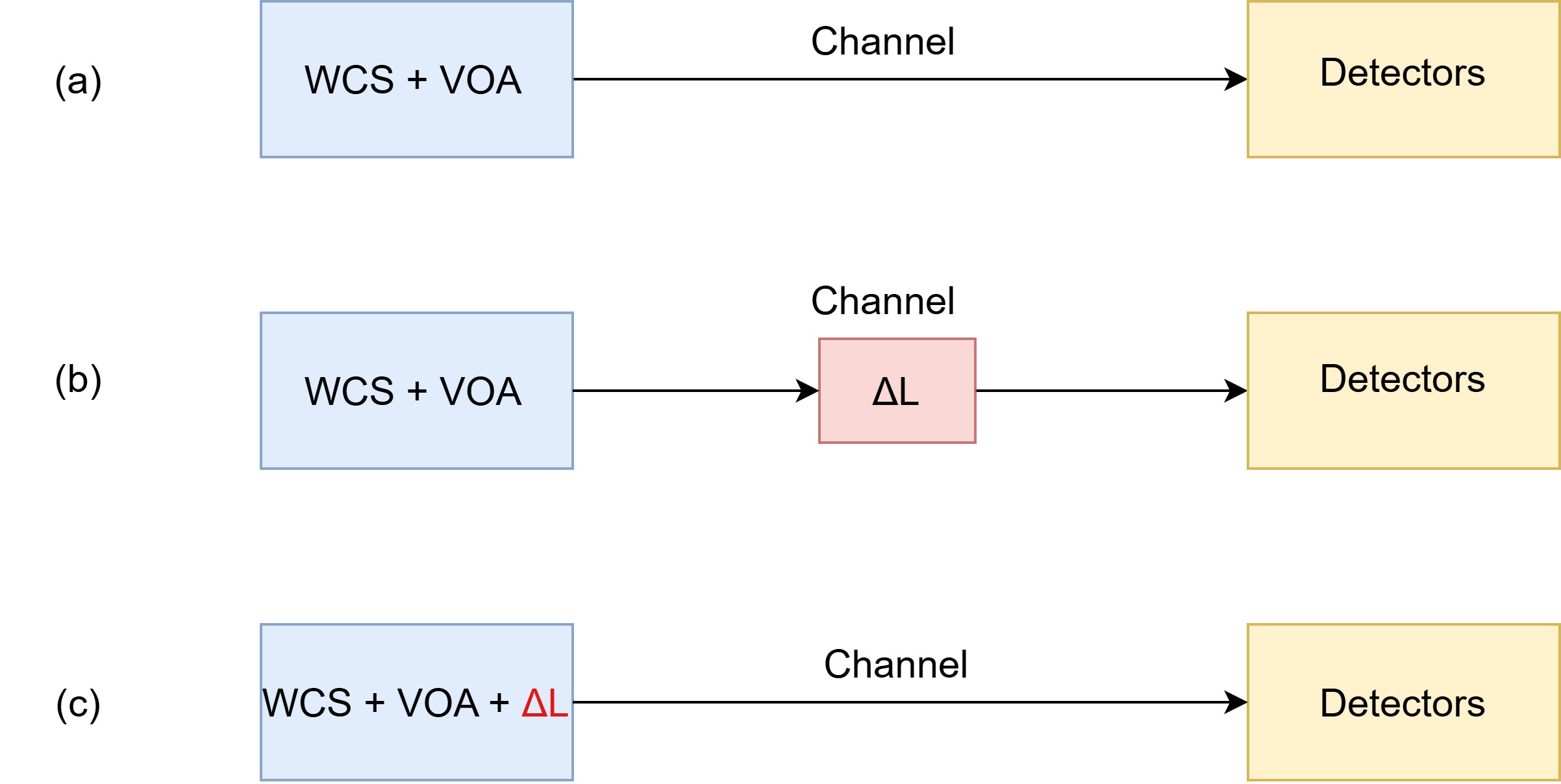}
    \caption{Schematic of the proposed validation test. (a) Modeling the overall system to a transmitter (WCS+VOA), a channel, and the receiver/detectors. (b) Inducing the loss $\Delta L$ into the transmission channel. (c) Inducing the same loss $\Delta L$ into the transmitter/WCS+VOA system.}
    \label{fig:Validation}
\end{figure}

To validate the overall simulation system, we have performed a validation check to understand and analyze the system's response to an induced loss under two cases. Figure \ref{fig:Validation} illustrates the two cases in detail. The overall system can be approximated as shown in Figure \ref{fig:Validation} (a), the sender/WCS+VOA combination, the channel for transmission, and the receiver/detectors. To validate the system, the two cases considered are: (i) as shown in Figure \ref{fig:Validation} (b), a loss $\Delta L$ is introduced into the transmission channel, and (ii) as shown in Figure \ref{fig:Validation} (c), the same loss $\Delta L$ is introduced into the WCS+VOA system.

Theoretically, the click counts in both case (i) and case (ii) should match because a lossy channel acting on a coherent state simply reduces the mean photon number. We know that for a Poisson distribution, $P_n(\mu) = e^{-\mu}\frac{\mu^n}{n!}$. Now, if we add a transmission factor $T_L$, then the effective mean photon number becomes $\mu_\mathrm{eff} = \mu T_L$. So, under the two cases of induced loss, the changes to the mean photon number $\mu$ and overall transmission efficiency $\eta$ would be:
\begin{equation*}
    \begin{cases}
    \text{Case 1: }\mu \rightarrow \mu, ~ \eta \rightarrow \eta T_L \\
    \text{Case 2: }\mu \rightarrow\mu T_L, ~ \eta \rightarrow \eta
\end{cases}
\end{equation*}

We know that the click probability is given by $p_\mathrm{click}=1-e^{-\mu \eta}$, so clearly, for both the cases, since the product of $\mu$ and $\eta$ remains the same, the click probability will also remain the same ($p_\mathrm{click}^{(1)}=p_\mathrm{click}^{(2)}$).

\begin{table}[htbp]
  \centering
  \caption{Comparison of unchanged and changed quantities between Case 1 and Case 2.}
  \label{tab:case_comparison}
  \renewcommand{\arraystretch}{1.3}
  \begin{tabularx}{\textwidth}{@{} >{\raggedright\arraybackslash}X >{\raggedleft\arraybackslash}p{1.65cm} >{\raggedleft\arraybackslash}p{1.65cm} @{\hspace{1.2em}} >{\raggedright\arraybackslash}X >{\raggedleft\arraybackslash}p{1.65cm} >{\raggedleft\arraybackslash}p{1.65cm} @{}}
    \toprule
    \textbf{Unchanged quantity} & \textbf{Case 1} & \textbf{Case 2} & \textbf{Changed quantity} & \textbf{Case 1} & \textbf{Case 2} \\
    \midrule
    Near-vacuum click slots & 7,949 & 7,949 & Signal $Z$ single-photon lower bound & 296,912 & 325,704 \\
    Weak-decoy click slots & 261,646 & 261,646 & Signal $X$ single-photon lower bound & 291,912 & 320,237 \\
    Signal click slots & 2,725,422 & 2,725,422 & $Z$ key subset lower bound & 290,412 & 319,204 \\
    Signal cross clicks & 575 & 575 & $Z$ phase-error upper bound & 12.8094\% & 11.9716\% \\
    Signal $Z$ QBER & 1.7568\% & 1.7568\% & Finite-key length (bits/pass) & 9,940 & 30,381 \\
    Signal $X$ QBER & 1.7555\% & 1.7555\% & Pass-average SKR (bits/s) & 16.567 & 50.635 \\
    \bottomrule
  \end{tabularx}
\end{table}
Table \ref{tab:case_comparison} shows a comparison between the quantities that change and those that remain invariant when an extra line loss of 0.5 dB is introduced under the two cases. From the tabulated results, it is clear that while the click counts and QBER remain unchanged in both cases as expected, on the other hand, the single-photon lower bounds and the final secret-key rate are not invariant under this transformation. This is because, moving the additional attenuation from the channel into Alice's WCS+VOA system changes the emitted photon-number distribution used in the decoy analysis, thereby changing the finite-key bounds.

\begin{figure}[t]
    \centering
    \includegraphics[width=0.55\linewidth]{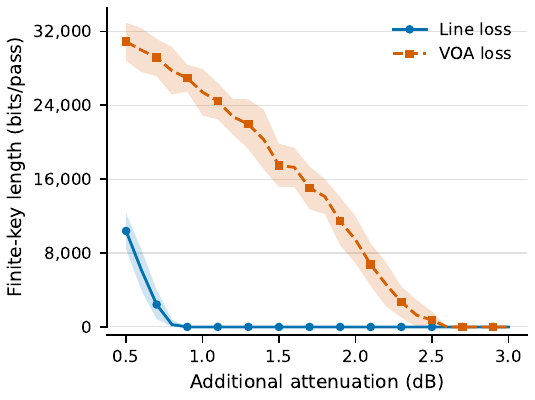}
    \caption{Finite-key length per 600s satellite pass versus additional optical attenuation added either in the transmission line (blue curve) or at Alice's variable optical attenuator (VOA) (orange curve). Curves show the mean over 20 paired realizations, and the shaded bands show $\pm1$ sample standard deviation with the lower edge clipped at zero.}
    \label{fig:loss_placement_sweep}
\end{figure}

To further investigate the effect of this induced loss and how it affects the final secret-key length, we have swept the induced loss from 0.5 dB to 3.0 dB in steps of 0.1 dB and compared the results for the two cases. Figure \ref{fig:loss_placement_sweep} shows the final finite-key length (bits/pass) as a function of the additional attenuation for the two cases. Each curve shows the mean over 20 realizations with a shaded band showing $\pm1$ standard deviation. With the error-correction leakage cap fixed at 120,000 bits per pass, the first sampled attenuation at which all the 20 realizations yield zero key is 0.9 dB for line loss and 2.7 dB for VOA loss.

\section{Discussion}
Detector-efficiency mismatch and PBS leakage affected the finite-key bound through different parts of the receiver model. Matching the two detector efficiencies within each basis arm, while preserving the mean efficiency of each arm, left the signal QBER close to $1.74\%$ in both bases. The mean upper bound on the $Z-$basis phase-error rate nevertheless decreased from $12.32\%$ to $10.01\%$, and the mean pass-average secret key rate increased from 53.20 to 90.41 bits/s. Within-arm matching makes conclusive single-photon response proportional to the identity in each arm under the modeled conditions, reducing the mismatch term in the phase-error bound. The receiver retains its unequal basis-arm throughput, which is accounted for separately in the bound. This comparison shows why receiver configurations with similar QBER can yield substantially different finite-key rates.

Reducing only the $X-$arm PBS extinction ratio from 30 to 20 dB primarily changed the statistics of the test basis. The mean $X-$basis signal QBER increased from $1.75\%$ to $2.61\%$, while the mean $Z-$basis QBER remained near $1.74\%$. The higher error rate in the test basis carried through to parameter estimation, raising the mean phase-error upper bound to $14.21\%$ and reducing the mean secret key rate to 24.70 bits/s. The two receiver comparisons therefore identify distinct quantities to characterize experimentally. Within-arm detector efficiencies determine how the acceptance probability depends on the input polarization, while the extinction ratio of the test-basis PBS affects the observed statistics used to constrain the phase error.

Finite statistics also made a substantial contribution. In the reference realization, the $12.32\%$ phase-error upper bound comprised 4.09 percentage points from the upper-bounded $X-$basis single-photon error count, 2.33 from the receiver-mismatch term, and 5.91 from the finite-sample term. The finite-sample term was the largest of the three for this pass. The comparison with matched detectors thus describes one avenue for reducing the phase-error bound, while the aperture and gate sweeps show how that bound also responds to changes in the amount and quality of the accepted data.

Under the fixed background and dark-count rates used in the aperture sweep, a larger aperture increased signal collection and reduced the relative contribution of noise to the accepted detections. The mean secret key rate increased sharply once the simulated passes yielded enough detections for a positive finite-key bound. In particular, changing the aperture from 0.300 to 0.325 m moved the result from zero key in all 20 realizations to positive key in all 20. That interval describes where the onset occurred on the sampled grid for the specified pass, receiver, and noise settings. In a ground terminal, changing the aperture can also change the collected background through its interaction with the field of view and optical filtering. The rate gain from a larger aperture therefore depends on how those quantities scale in the terminal design.

The timing-gate sweep exposed a trade-off between enough signal detections for finite-key estimation and suppressing noise. At 100 ps, the signal QBER was close to $1.67\%$, but the sifted block was small and the finite-key bound was zero in every realization. At the other end of the sweep, widening the gate continued to admit background and dark counts after the temporal acceptance of the signal had nearly saturated. The mean secret key rate was highest at the sampled width of 425 ps, with nearly the same value at 450 ps. The broad peak supports choosing a gate near that range for the modeled timing and noise parameters. Its location depends on the arrival-time distribution and the in-gate noise rate, both of which can be measured when characterizing the receiver.

The reported rates are averages over a prescribed 600 s zenith pass with fixed atmospheric, pointing, and receiver parameters. The repeated runs quantify the variability due to the simulated detection statistics for a given configuration. Applying the model to a specific ground station would require a pass geometry and time-dependent link and background inputs appropriate to that station. Applying the receiver bound would also require characterizing the accepted optical modes and verifying that the detector efficiencies, polarization routing, and click-assignment rules satisfy the receiver model used in Section \ref{sec:3}.

The key lengths are conditional on reconciliation staying within the specified leakage budget and on successful verification. Experimentally, the public reconciliation transcript and verification outcome would determine whether those conditions were met for each pass. Within these assumptions, the simulation connects receiver characterization and link design to the same finite-key calculation. This connection is particularly useful when a receiver change leaves the raw-key QBER nearly constant, as in the detector-efficiency comparison, or when a setting with low QBER yields too few accepted events to produce key, as in the narrow-gate regime.

\section{Conclusion}
In this work, we developed an end-to-end finite-key simulation of satellite-to-ground decoy-state BB84 protocol with a passive polarization receiver. The model links time-dependent channel loss, timing-gate acceptance, and detector-level click statistics to a single-pass secret key bound. It incorporated finite-size decoy-state estimation and a phase-error bound that accounts for the modeled receiver asymmetry. We have also validated the end-to-end system by performing a loss-induced invariance check under two cases: (i) loss induced into the channel and (ii) loss induced into the transmitting variable optical attenuator (VOA).

For the reference 600 s zenith pass, the mean pass-average secret key rate was $53.20\pm 3.55$ bits/s across 20 realizations, where the uncertainty is one sample standard deviation. Matching the detector efficiencies within each basis arm increased the mean rate to $90.41$ bits/s with little change in signal QBER. Reducing the $X-$arm PBS extinction ratio from 30 to 20 dB increased the test-basis error rate and lowered the mean secret key rate to 24.70 bits/s. These comparisons show how receiver imperfections can affect the inferred phase error and achievable key length even when the raw-key QBER remains nearly constant.

Under the modeled background and timing conditions, increasing the receiver aperture improved the finite-key rate, while timing-gate sweep showed a broad maximum around 425-450 ps. Together, the receiver comparisons and sensitivity sweeps show how detector matching, PBS extinction ratio, and optical and timing settings can be evaluated against the same finite-key criterion for a specified satellite pass.


\section*{Disclosures}
\textbf{Affiliation} The authors are affiliated with amPICQ India Private Limited, where this work was carried out.

\textbf{Use of generative AI} The authors used AI tools (ChatGPT, QuillBot) for copyediting, wording suggestions, and figure editing. All equations, simulation code, finite-key calculations, and cited references were written or independently verified by the authors, who take full responsibility for the final manuscript and reported results.

\section*{Data Availability}
 Data underlying the results presented in this paper are not publicly available at this time but maybe obtained from the authors upon reasonable request.

\bibliographystyle{unsrt}  
\bibliography{references}

\end{document}